\documentclass[pdflatex,sn-nature]{sn-jnl}
\DeclareFontShape{OT1}{cmr}{bx}{n}{<->ssub * cmr/m/n}{}\DeclareFontShape{OT1}{cmr}{bx}{it}{<->ssub * cmr/m/it}{}\DeclareFontShape{OT1}{cmr}{b}{n}{<->ssub * cmr/m/n}{}

\usepackage{graphicx}
\usepackage{amsmath,amssymb}
\usepackage{booktabs}
\usepackage{xcolor}   
\usepackage[title]{appendix}
\graphicspath{{Figures/}}
\let\orcidlogo\relax
\usepackage{orcidlink}

\newcommand{\OK}{\Omega_{\rm K}}
\newcommand{\Op}{\Omega_{\rm p}}
\newcommand{\Msun}{M_\odot}
\newcommand{\degyr}{^\circ\,{\rm yr}^{-1}}

\begin{document}

\title{Evidence against local gravitational instability in the massive protoplanetary disk of WaOph 6}

\author*[1,2]{\fnm{Nicol\'as} \sur{Viaux}}\email{nicolas.viaux@usm.cl}
\author[1]{\fnm{Alejandra} \sur{Rojas Lilay\'u}} 
\author[3,4,5]{\fnm{James} \sur{Miley}}

\affil*[1]{\orgdiv{Departamento de F\'isica}, \orgname{Universidad T\'ecnica Federico Santa Mar\'ia}, \orgaddress{\street{Vicu\~{n}a Mackenna 3939, San Joaqu\'in}, \city{Santiago}, \country{Chile}}}
\affil[2]{\orgname{Millennium Institute for Subatomic Physics at the High-Energy Frontier (SAPHIR)}, \orgaddress{\city{Santiago}, \country{Chile}}}
\affil[3]{\orgname{Joint ALMA Observatory}, \orgaddress{\street{Alonso de C\'ordova 3107, Vitacura}, \city{Santiago}, \country{Chile}}}
\affil[4]{\orgname{European Southern Observatory}, \orgaddress{\street{Alonso de C\'ordova 3107, Vitacura}, \city{Santiago}, \country{Chile}}}
\affil[5]{\orgname{Millennium Nucleus on Young Exoplanets and their Moons (YEMS)}, \orgaddress{\country{Chile}}}

\abstract{Spirals in massive protoplanetary disks may signal gravitational instability, a possible route to wide-orbit giant planets, or a companion. How a spiral moves tells the two apart: spirals sustained by the gravity of the disk turn with the gas at every radius and wind up, whereas a wave launched by a companion turns as a single pattern. Here we report the first measurement of the motion of the millimetre spiral of WaOph~6, a massive disk where it has been attributed to gravitational instability.
We modeled the spiral as a single free-form pattern fitted to the visibilities to study its motion over a period of 7.8 years using the Atacama Large Millimeter/submillimeter Array (ALMA). Between 34 and 60~au the angular speed of the pattern changes by $-0.07\pm0.24$ degrees per year, whereas that of the gas changes by 1.07 degrees per year. Keplerian shear is disfavoured at $3.0$--$4.1\sigma$, and the motion is consistent with a rigid pattern. The disk is gravitationally stable where the spiral is seen (Toomre parameter 11--17). These results provide evidence against local gravitational instability as the origin of the spiral and demonstrate the importance of studying motion in millimeter disk structures over time, as this offers insights into how they form.}

\keywords{protoplanetary disks, spiral structures, gravitational instability, planet formation, interferometry}

\maketitle

Giant planets are found on orbits tens of astronomical units wide, where growth by the accretion of solids is slow compared with the lifetime of a disk. One alternative is that a young, massive disk becomes unstable under its own gravity and develops spiral density waves that concentrate material or fragment it directly\cite{boss1997,kratter2016,cossins2009,dong2015}. Spirals are indeed seen in the millimetre continuum of a few young disks, among them Elias~2-27, IM~Lup and WaOph~6\cite{perez2016,huang2018spirals}, where the emission traces large dust grains near the midplane. A spiral, however, does not reveal its cause: a planet or a stellar companion excites spiral density waves as well\cite{goldreich1979,ogilvie2002,bae2018}, and the two mechanisms produce shapes similar enough that morphology alone has not settled the question\cite{meru2017,dong2018}.

What separates them is how the spiral moves\cite{ren2020,xie2021}. In a disk that is locally unstable and regulated by cooling, the arms are transient features that corotate with the gas, so that each part advances at the local Keplerian angular speed; the inner parts overtake the outer ones and the spiral winds up\cite{cossins2009}. A wave excited by a companion turns instead at the orbital frequency of its driver at every radius\cite{goldreich1979,ogilvie2002}, as does a global mode, and spirals driven by infalling material propagate at a constant\cite{longarini2025b} or very low\cite{huhn2026} pattern speed; in all these cases the spiral turns as a rigid shape (Extended Data Fig.~\ref{fig:ed_shear}, panels c and d). Multi-epoch imaging in scattered light has used this difference to show that the arms of MWC~758, SAO~206462 and HD~100453 move as rigid patterns rather than with the local Keplerian speed, constraining the orbits of their drivers and, in HD~100453, recovering that of a known companion\cite{ren2018,ren2020,xie2021,xie2023,latour2026}. Scattered light, however, traces small grains at the surface of the disk, whereas planets on wide orbits would form near the midplane, which is seen in the millimetre continuum.

In the millimetre continuum the test requires high-resolution observations several years apart and control of the calibration and geometry of each epoch to a fraction of a degree; it has so far been attempted in one disk, IM~Lup\cite{yoshida2025,hiraide2026}. WaOph~6 is a natural target. Its disk is among the most massive known relative to its star, with a disk-to-star mass ratio of 0.22 measured from the rotation of the gas\cite{pezzotta2026}, close to the value of about 0.25 above which spirals driven by gravitational instability are expected to be observable in compact disks\cite{hall2019}, and its spiral has been proposed to arise from that instability\cite{pezzotta2026}. WaOph~6 is a K6 T~Tauri star in Ophiuchus, at a distance of 122.5~pc from its Gaia DR3 parallax of $8.162\pm0.023$~mas\cite{gaia2023}. Its two-armed spiral extends from about 25 to 75~au and was resolved at about 7~au by the DSHARP programme\cite{andrews2018,huang2018spirals}, with a discontinuity near 50~au\cite{huang2018spirals,brownsevilla2021}. We use `spiral' and `arm' to describe the shape of this substructure, as those works do, without presupposing that it is a density wave, and we refer to its two branches as arms A and B (see Fig.~\ref{fig:arms}). Here we measure how this spiral moves.

\section*{Results}

\subsection*{Observations and calibration}

The Atacama Large Millimeter/submillimeter Array (ALMA) observed WaOph~6 at 1.3~mm in 2017, 2021 and 2025 (Table~\ref{tab:obs}). The deep observations of 2017 and 2025 are 7.78~yr apart, long enough for gas in Keplerian rotation around a star of $1.06\,\Msun$ to advance by $14.5^\circ$ at 34~au but only by $6.2^\circ$ at 60~au: a spiral that turned with the gas would be sheared by $8.3^\circ$ between the two epochs. The short observation of 2021 provides an independent check of the detection. All epochs were calibrated from the raw data with a single procedure, which includes an incremental phase self-calibration and an amplitude self-calibration against a model of the disk (Methods). After subtraction of an axisymmetric model fitted in the visibilities, and with all epochs imaged at a common resolution of $0.15''$, the spiral stands out in every epoch (Fig.~\ref{fig:arms}). In the visibilities, the pattern fitted to 2017, used as a matched filter, detects the spiral at $21\sigma$ in 2025 and $18\sigma$ in 2021 (Methods). Before this subtraction the spiral is already visible as a faint S-shaped modulation of the inner disk in 2017 and 2025, along the crests of Fig.~\ref{fig:arms} (Extended Data Fig.~\ref{fig:ed_raw}); its contrast of about 8 per cent makes it much clearer in the residuals. The detection holds along the whole spiral: when each arm is divided into four radial segments, every segment between 30 and 66~au is detected at $3.5\sigma$ or more in both 2017 and 2025 (Extended Data Fig.~\ref{fig:ed_signif}), so the pattern is constrained at all the radii used to measure its motion.

\subsection*{Motion of the spiral substructure}

To measure the motion we work directly with the visibilities, following approaches that fit spiral structure there\cite{stevenson2024}. The non-axisymmetric emission is described by a pattern of free shape, a Fourier series in azimuth with modes $m=2$--12 whose amplitudes vary linearly between radial nodes every 3~au from 30 to 66~au. The same pattern is fitted to both epochs, and between them it is allowed to rotate by an angle that may depend on radius.

To express that rotation as a single physical quantity we construct an estimator, the shear factor $f$. Let $r$ be the distance from the star in the plane of the disk, $\OK(r)=(GM_\star/r^3)^{1/2}$ the Keplerian angular speed of the gas, and $\Op(r)$ the angular speed of the pattern at radius $r$, so that between two epochs separated by $\Delta t$ the pattern at $r$ turns by $\Op(r)\,\Delta t$. We write
\begin{equation}
\Op(r)=\Omega_0+f\,[\OK(r)-\OK(r_0)],
\end{equation}
where $r_0=40$~au is a reference radius near the middle of the spiral and $\Omega_0=\Op(r_0)$ is the angular speed of the pattern there, a free parameter of the fit. The first term is a rotation of the pattern as a whole; the second describes how its speed changes with radius, in units of the Keplerian shear of the gas. The shear factor is therefore the ratio of the shear of the pattern to that of the gas. For $f=0$ the pattern turns at $\Omega_0$ at every radius, as a rigid shape that keeps its form, as expected for a wave excited by a companion or for a global mode; for $f=1$ each part of the pattern moves with the gas at its own radius, as expected for spirals produced by local gravitational instability, and the spiral winds up. Because $f$ depends only on the difference of rotation between radii, it is insensitive to the relative orientation of the two epochs, which affects only $\Omega_0$. Extended Data Fig.~\ref{fig:ed_shear} illustrates the estimator. Panel a) shows the angular speed of the pattern for $f=0$, 0.5 and 1, all equal to $\Omega_0$ at $r_0$. Panel b) shows what this means over our 7.78-yr baseline: relative to $r_0$, a Keplerian pattern is displaced by about $+6^\circ$ at 30~au and $-6^\circ$ at 66~au, whereas a rigid pattern is not displaced at all; this differential displacement is the signal we measure. Panels c) and d) show the consequence over a longer time: after 40~yr a rigid spiral has turned without changing its shape, whereas a Keplerian one has turned by $55^\circ$ near its inner end and by only $4^\circ$ near its outer end and has wound up. In physical units, $f$ corresponds to a difference of angular speed of the pattern between 34 and 60~au of $\Delta\Op=f\,[\OK(34~{\rm au})-\OK(60~{\rm au})]$, which is $1.07\degyr$ for $f=1$ (Methods). The estimator generalizes the comparison of rigid and Keplerian models used in scattered light\cite{ren2020}, which correspond to $f=0$ and $f=1$.

Because the signal is a shear of a few degrees, the geometry of the disk matters, as the differing conclusions reached for IM~Lup show\cite{yoshida2025,hiraide2026}. We fit it together with the spiral, which gives an inclination of $47.4\pm0.2^\circ$ and a position angle of $173.5\pm0.3^\circ$; a fit of the axisymmetric emission alone would be biased by the arms\cite{aizawa2024}, as our simulations confirm (Methods). Fitted separately (the separate-fit geometries), the two epochs give slightly different geometries, $+0.5^\circ$ in inclination and $-1.2^\circ$ in position angle from 2017 to 2025, with no change of scale. A disk cannot change its orientation in eight years; the difference may arise from the different coverage of the $uv$ plane in the two epochs or from the influence of the spiral on the fit, and the fit absorbs it through an effective geometry for each epoch; the effective geometries of the estimator, profiled together with the shear, differ only by $+0.2^\circ$ in inclination (Extended Data Table~\ref{tab:ed_geom} and Extended Data Fig.~\ref{fig:ed_resgeo}; Methods).

\begin{figure}[t]
\centering
\includegraphics[width=\textwidth]{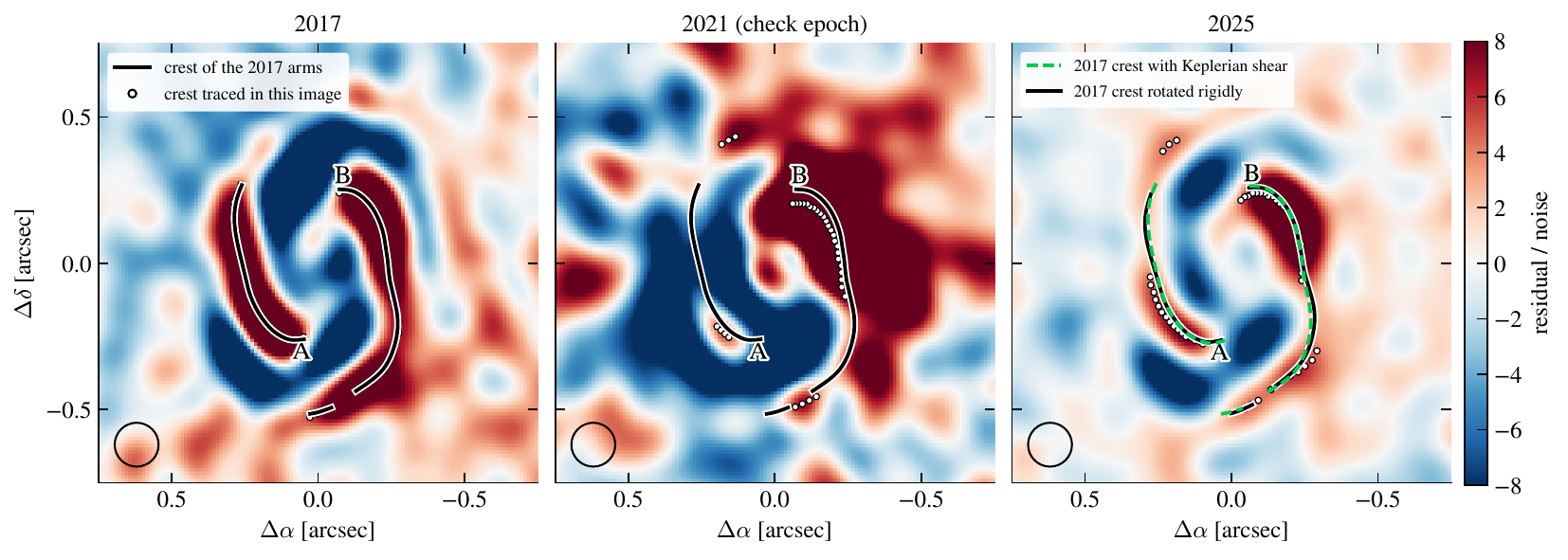}
\caption{The spiral substructure of WaOph~6 in 2017 and 2025. Residual images after subtraction of an axisymmetric model fitted in the visibilities, in units of the noise of each image, at a common resolution of $0.15''$ (circle), made from the adopted visibilities as in Extended Data Fig.~\ref{fig:ed_resgeo}, with the effective geometry of each epoch (that of the joint fit for 2021). Black lines: crest of the arms A and B traced in the 2017 residual; in the 2025 panel the same crest is rotated by $4.3^\circ$, the rigid rotation fitted in the visibilities, and in the 2021 panel it is drawn without rotation. Green dashed line (2025 panel): the 2017 crest displaced as it would be by Keplerian shear, $4.3^\circ$ at 40~au plus the shear of the gas over 7.78~yr; at the ends of the arms the two lines differ by at most $0.05''$, less than the beam, which is why the measurement is made in the visibilities. Open circles: crest traced independently in each image. The 2021 epoch is used as a check.}\label{fig:arms}
\end{figure}

\begin{figure}[t]
\centering
\includegraphics[width=0.75\textwidth]{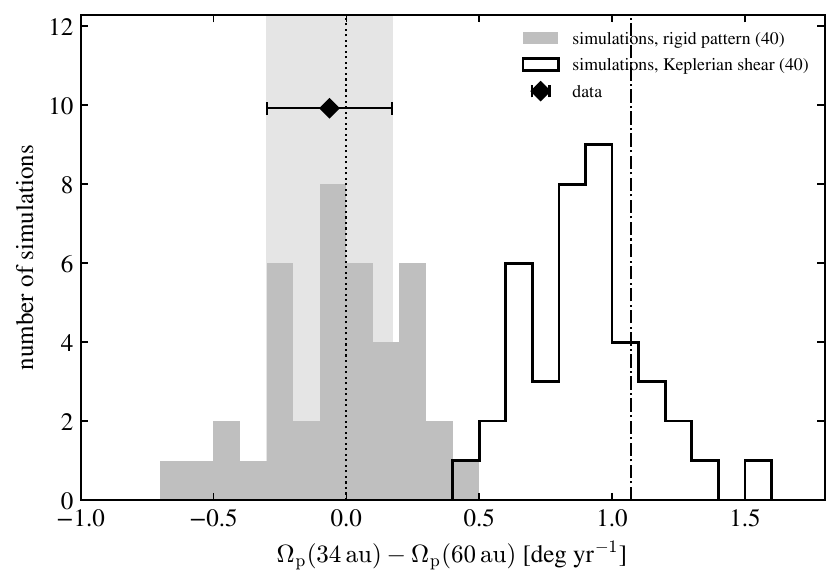}
\caption{Shear of the pattern in the data and in simulations with a known shear. Difference of angular speed of the pattern between 34 and 60~au, $f\,[\OK(34~{\rm au})-\OK(60~{\rm au})]$, with the effective geometry of each epoch profiled. Histograms: 40 simulations with Keplerian shear (open) and 40 with a rigid pattern (grey), in which a continuous pattern is injected and analysed in the same way as the data. Diamond and grey band: the data, with statistical and systematic uncertainties added in quadrature. Vertical lines: rigid pattern (dotted) and Keplerian shear of the gas (dash-dotted).}\label{fig:delta}
\end{figure}

The fit gives $f=-0.06\pm0.22\,({\rm stat})\pm0.06\,({\rm sys})$, which corresponds to
\begin{equation}
\Delta\Op=-0.07\pm0.23\,({\rm stat})\pm0.06\,({\rm sys})\degyr,
\end{equation}
whereas the gas changes by $1.07\degyr$ (Fig.~\ref{fig:delta}). The spiral therefore does not wind with the gas: Keplerian shear is disfavoured at $4.1\sigma$, or at $3.0\sigma$ allowing for random errors in the geometry larger than those of the fit (Methods), and the motion is consistent with a rigid pattern. The images show the same behaviour (Fig.~\ref{fig:arms}): the crest of the arms traced in 2017, rotated rigidly by the angle fitted in the visibilities, follows the spiral of 2025 from its inner to its outer end, together with the crest traced independently in the 2025 image, whereas Keplerian shear would have displaced the two ends in opposite directions by about $6^\circ$ (green line in Fig.~\ref{fig:arms}).

The uncertainty and the significance come from simulations rather than from the formal errors of the fit. We injected a continuous version of the fitted pattern, moving either with Keplerian shear or rigidly, into a model of the data with the noise and coverage of the observations and, in half of the cases, with the difference of geometry between the epochs, and analysed it exactly as the data. The analysis recovers $f\approx0.9$ and $f\approx0$, respectively, and none of the 80 Keplerian simulations comes as close to rigid rotation as the data (Fig.~\ref{fig:delta}). The data also pass the corresponding null test: the two long-baseline observations of 2017, analysed as two epochs of the same sky, show no motion and receive the same effective geometry. Splits of the data into halves, and a pattern injected over a wider range of radii, confirm the result, and random errors of $0.5^\circ$ in the geometry of each epoch neither create a rigid pattern nor hide Keplerian shear (Methods). Fitting the geometry of each epoch separately with the axisymmetric method used for IM~Lup by ref.~\cite{hiraide2026}\cite{aizawa2024} also gives a rigid pattern (Methods).

Because the treatment of the geometry is the main source of disagreement in the case of IM~Lup\cite{yoshida2025,hiraide2026}, we tested it directly. The result requires the geometry of each epoch to be fitted together with the spiral. Simulations of complete scenarios show that fitting the geometry of each epoch does not absorb a real shear: a Keplerian pattern with the same geometry in both epochs is assigned no difference of geometry and is recovered as Keplerian, whereas a rigid pattern with the small difference of geometry that the data prefer reproduces all the quantities measured in the data (Extended Data Table~\ref{tab:ed_scen}; Methods). With a single geometry imposed on both epochs, the grid templates give $f=0.04$ ($3.9\sigma$ from Keplerian shear) but the analytic ones give $f=0.50$, which does not separate the two hypotheses. A fit of the axisymmetric emission alone, as used for IM~Lup\cite{hiraide2026}, is biased by the arms by about $1^\circ$ in inclination and $2^\circ$ in position angle, by amounts that change between the epochs, so the geometry must be fitted to each epoch (Methods). This sensitivity comes from baselines shorter than 300~k$\lambda$: without them, all the geometries we tried give a rigid pattern, and Keplerian shear is disfavoured at about $2.5\sigma$ (Methods). Restricting the 2017 data to the baselines of 2025 does not change the result either.

The rotation of the pattern as a whole is less precisely determined, because it depends on the registration of the two epochs: $4.7\pm2.7^\circ$ between the epochs (Extended Data Fig.~\ref{fig:ed_rot}), or $\Op=0.60\pm0.35\degyr$. For a rigid pattern, this places the corotation radius beyond about 45~au at 95 per cent confidence.

\subsection*{Gas rotation and gravitational stability}

\begin{figure}[t]
\centering
\includegraphics[width=\textwidth]{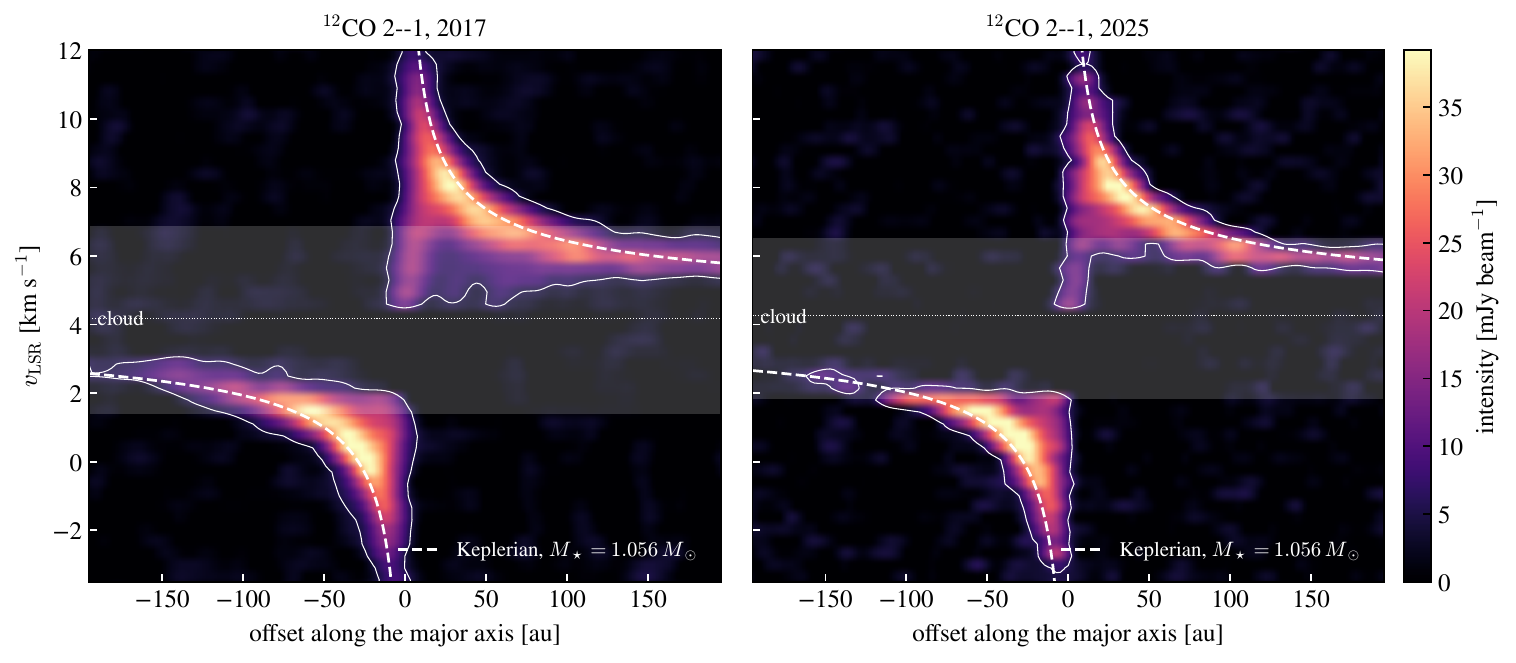}\\[0.5em]
\includegraphics[width=0.62\textwidth]{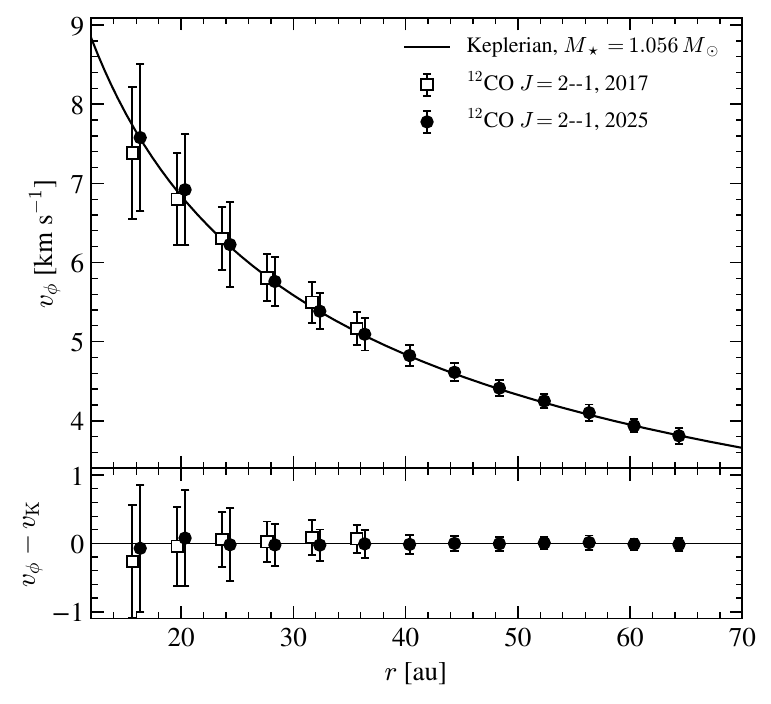}
\caption{The gas rotates in a Keplerian fashion. Top: position--velocity diagrams of $^{12}$CO $J=2$--1 along the major axis of the disk in 2017 and 2025, averaged over one beam across the cut. White contour: $5\sigma$. Dashed line: Keplerian curve for $M_\star=1.056\,\Msun$ and an inclination of $47.4^\circ$, for the midplane. Grey band: velocities contaminated by the Ophiuchus cloud. Bottom: azimuthal velocity per ring in 2017 (open squares) and 2025 (filled circles) with $1\sigma$ uncertainties, the Keplerian curve, and the residuals.}\label{fig:gas}
\end{figure}

The gas provides the reference against which this motion is judged. The $^{12}$CO $J=2$--1 line, observed in 2017 and 2025, shows in position--velocity diagrams along the major axis the two wings expected for rotation, both followed in both epochs by a single Keplerian curve (Fig.~\ref{fig:gas}); channels near the systemic velocity are contaminated by the Ophiuchus cloud (Extended Data Fig.~\ref{fig:ed_channels}). A Keplerian fit to the azimuthal velocity measured in rings between 16 and 64~au (Fig.~\ref{fig:gas}, bottom) gives $M_\star=1.056\pm0.017\,\Msun$, consistent between the epochs and with the purely Keplerian fits of ref.~\cite{pezzotta2026}. When the self-gravity of the disk is included in their model, the mass divides into a star of $0.956\,\Msun$ and a gas disk of $0.21\,\Msun$, but only $0.02\,\Msun$ of that disk lies inside 64~au, a 1 per cent effect on the rotation. The gas therefore turns at $1.9\degyr$ at 34~au and $0.8\degyr$ at 60~au, a shear that the pattern does not follow.

\begin{figure}[t]
\centering
\includegraphics[width=0.62\textwidth]{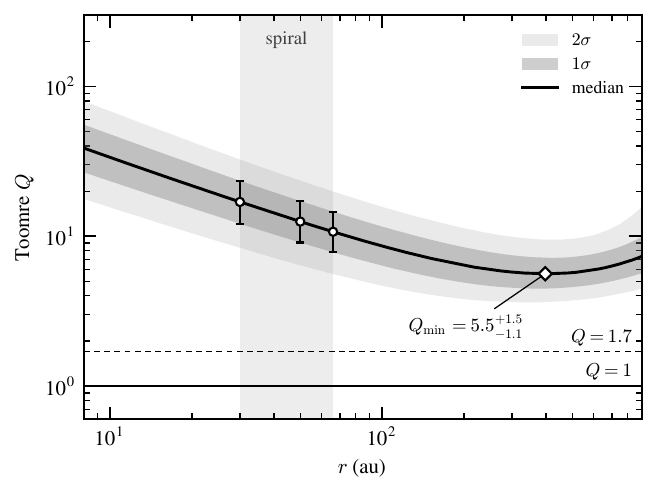}
\caption{Toomre parameter of the disk. $Q$ as a function of radius, computed with the Keplerian frequency for the stellar mass of this work and with the gas surface density and midplane temperature of ref.~\cite{pezzotta2026}. Line and bands: median and $1\sigma$ and $2\sigma$ intervals from a Monte Carlo propagation of the uncertainties of the inputs. Circles: values at 30, 50 and 66~au quoted in the text; diamond: minimum of the profile. Horizontal lines: $Q=1$ and $Q=1.7$. Shaded region: radial range of the spiral substructure.}\label{fig:toomre}
\end{figure}

The same disk model shows whether the disk could sustain gravitational instability where the spiral is seen. A disk is unstable to its own gravity when the Toomre parameter\cite{toomre1964}, $Q=c_{\rm s}\OK/(\pi G\Sigma)$, is of order unity, and non-axisymmetric modes grow below $Q\approx1.5$--1.7 (refs.~\cite{kratter2016,durisen2007}). With our stellar mass and the gas surface density and midplane temperature of ref.~\cite{pezzotta2026}, $Q=16.9^{+6.5}_{-4.8}$ at 30~au, $12.5^{+4.7}_{-3.4}$ at 50~au and $10.7^{+3.9}_{-2.9}$ at 66~au (Fig.~\ref{fig:toomre}), an order of magnitude above that threshold; even the lower bound of the $2\sigma$ interval stays well above it across the spiral. The minimum of the profile, $Q=5.5^{+1.5}_{-1.1}$, lies at about 400~au, far outside the spiral, close to the value of 5.4 found in that work, and an earlier estimate with a lower disk mass also found the disk stable at these radii\cite{brownsevilla2021}.

\section*{Discussion}

The spiral of WaOph~6 does not wind with the gas, and the disk is gravitationally stable where the spiral is seen. The two results rest on different measurements, the motion of the dust pattern and the mass of the disk, and both argue against local gravitational instability, in which the spirals corotate with the gas. This is notable because WaOph~6 is a favourable case for that instability: its disk is close to the mass above which gravitationally driven spirals are expected to be observable\cite{hall2019}, and its spiral has been attributed to them\cite{pezzotta2026}. Even so, the disk model used for that attribution encloses only about 1.5 per cent of the stellar mass within 50~au, far less than in AB~Aur, where kinematic features attributed to the instability imply a disk of 0.1--0.3 stellar masses within the region of the spirals\cite{speedie2024}, although the same features can be produced by infall onto a disk without self-gravity\cite{calcino2026}.

A pattern that does not shear with the gas points instead to a driver with a single angular speed. A companion is one candidate, and a mass above ten Jupiter masses at 140~au has been proposed from hydrodynamical models\cite{brownsevilla2021}; a global mode of a massive disk, or spirals driven by infall, which propagate at a constant\cite{longarini2025b} or very low\cite{huhn2026} pattern speed, are others. The rotation of the pattern places the corotation radius of such a driver beyond about 45~au, consistent with a companion in the gap at 79~au\cite{huang2018spirals} or at 140~au. Within the spiral we find no compact source, which limits the dust of a circumplanetary disk to less than 0.03 Earth masses between 45 and 70~au, and the contrast of the spiral is the same in both epochs within 12 per cent (Methods).

A spiral in a massive disk is therefore not by itself a sign that the disk is fragmenting into planets. The spirals of massive disks studied so far span the possibilities: in AB~Aur the gas shows kinematic features attributed to self-gravity\cite{speedie2024}, which can also be produced by infall\cite{calcino2026}, in IM~Lup a winding of the spiral has been reported\cite{yoshida2025}, with a significance that depends on the adopted geometry\cite{hiraide2026}, and in WaOph~6 the spiral does not wind when the geometry of each epoch is fitted together with the spiral. Multi-epoch observations of other two-armed millimetre spirals, such as that of Elias~2-27\cite{perez2016}, analysed in the same way, would show whether the behaviour of WaOph~6 is common among massive disks. The motion of millimetre spirals offers a direct test of their origin, complementary to the kinematic signatures of self-gravity in the gas\cite{speedie2024}, and the approach used here, a free-form pattern fitted in the visibilities with the geometry of each epoch modelled and the significance calibrated by injection, can be applied to the other millimetre spirals. A further epoch at the resolution of 2017 would measure the pattern speed itself, and with it the corotation radius of the driver.

\begin{table}[t]
\caption{Observations. ALMA Band~6 observations of WaOph~6 used in this work. The beam and the noise are those of the continuum image of each epoch; the analysis is done on the visibilities.}\label{tab:obs}
\footnotesize\setlength{\tabcolsep}{3pt}
\begin{tabular}{@{}llllll@{}}
\toprule
Epoch & Project & Dates & Baselines & Beam & Noise \\
 & & & (k$\lambda$) & (arcsec) & ($\mu$Jy~beam$^{-1}$) \\
\midrule
2017.64 & 2016.1.00484.L\cite{andrews2018} & 9 May, 9 Sep, 20 Sep 2017 & 12--8,807 & $0.081\times0.039$ & 15 \\
2021.51 & 2019.1.01792.S & 7 Jul 2021 & 20--2,907 & $0.127\times0.093$ & 39 \\
2025.42 & 2024.1.00163.S & 2 Jun 2025 & 49--2,816 & $0.113\times0.082$ & 27 \\
\botrule
\end{tabular}
\end{table}

\section*{Methods}

\subsection*{Data and calibration}

The three data sets (Table~\ref{tab:obs}) were calibrated from the raw data with CASA\cite{casa2022} following the same procedure: flagging, antenna positions, system temperature, water vapour radiometer corrections, bandpass, phase and amplitude gains from the phase calibrator, and the flux scale from the ALMA calibrator catalogue. The 2017 epoch combines one compact and two extended configurations of the DSHARP programme\cite{andrews2018}, and the 2025 epoch consists of two consecutive executions. Each execution was registered to the centre of the disk, found with a Gaussian fit to its bright core in a quick image of that execution, before the executions of an epoch were combined; residual offsets of the centre are absorbed by the $m=1$ terms of the model, which are free in each epoch, and the inclination and position angle are fitted separately in the visibilities (see Geometry of the disk). The centres fitted to 2017 and 2025 differ by 4~mas, 3 per cent of the beam; the proper motion of the star does not enter, because each execution is registered to the centre of the disk. The emission of 2025 is 5--8 per cent fainter than that of 2017 at the same baselines, within the accuracy of the absolute flux calibration, and the ratio does not decrease with baseline, so there is no loss of coherence; rescaling 2025 to the flux of 2017 gives $f=-0.10$. Each epoch was then self-calibrated in phase against a CLEAN model in successive rounds of decreasing solution interval, each solved on the visibilities corrected by the previous rounds. The Stokes~$I$ visibilities were exported per channel without time averaging, with weights rescaled from the scatter between successive integrations. The mean dates of the epochs are 2017.64, 2021.51 and 2025.42. All measurements are made on the visibilities; images are used for display only.

The amplitudes were then self-calibrated against a model of the disk, with one solution per antenna and observation. The model is the sum of axisymmetric rings and $m=2$ terms, so that the spiral is not absorbed into the amplitude corrections. Errors in the amplitude calibration of individual antennas, of 9, 2 and 4 per cent r.m.s. in 2017, 2021 and 2025, scale the baselines of each antenna, which have particular orientations in the $uv$ plane, and so change the amplitude differently along different directions; this mimics a change in the elongation of the disk, that is, of its inclination. Injecting the errors measured in 2025 into a model of the disk with known inclination biases the fitted inclination by about $1^\circ$, and the self-calibration removes the bias. Without this step the inclination fitted to the data is biased by a few tenths of a degree and the shear factor moves by about 0.5, to negative values that are not reproduced by the simulations. Using instead the axisymmetric \texttt{frank} model together with the full pattern of the measurement gives the same amplitude corrections, the same effective geometries and the same shear factor.

To include the choices of calibration in the uncertainty, a second reduction of the raw data was carried out independently with CASA~6.6.6; it enters the systematic uncertainty described below.

\subsection*{Model of the visibilities}

We measure the motion in the visibilities rather than in images for three reasons, which we quantified with injections. When an image is deprojected to view the disk face-on, its round beam becomes elongated by a factor $1/\cos i\approx1.5$ along the direction of the minor axis; this elongated beam smears the emission unevenly with direction and creates a static $m=2$ residual aligned with the axes of the disk and common to all epochs; tracing the crest of the arms at 0.15--$0.20''$ recovers only 10--40 per cent of an injected rotation; and a $\chi^2$ computed per pixel treats the 254 pixels of a beam as independent and overstates the significance. These effects arise only when images are deprojected and compared; in the visibilities the model is projected with the geometry of the disk and the beam does not enter, so none of them affects our measurement.

The visibilities were averaged in cells of 20~k$\lambda$ out to 6,000~k$\lambda$. The axisymmetric emission of each epoch was fitted with \texttt{frank}\cite{jennings2020}, which represents the brightness as a Fourier--Bessel series and its visibilities through the Hankel transform,
\begin{equation}
I(r)=\sum_{k=1}^{N}c_k\,J_0\!\left(\frac{j_{0k}\,r}{R_{\rm out}}\right),\qquad V^{\rm axi}(q)=2\pi\int_0^{R_{\rm out}}I(r)\,J_0(2\pi qr)\,r\,{\rm d}r,
\end{equation}
where $J_0$ is the Bessel function of order zero, $j_{0k}$ its $k$th zero, and $q$ the length of the baseline deprojected with the geometry of the disk. The coefficients are found as the mean of a Gaussian process whose covariance is set by a power spectrum $p(q)$, with an inverse-gamma prior on each $p_k\propto p_k^{-\alpha}\exp(-p_0/p_k)$ and a prior on the smoothness of $\log p$ with weight $w_{\rm smooth}$ (ref.~\cite{jennings2020}). We used $N=300$, $R_{\rm out}=1.5''$, $\alpha=1.05$, $w_{\rm smooth}=10^{-4}$ and the default $p_0$, with a brightness that may be negative. The model of the visibilities of epoch $e$ is then
\begin{equation}
V_e(u,v)=V_e^{\rm axi}(q)+\sum_{k,m}\left[a_{km}\cos m(\phi-\Delta\phi_e(r_k))+b_{km}\sin m(\phi-\Delta\phi_e(r_k))\right]\widetilde{B}_k+N_e,
\end{equation}
where $\widetilde{B}_k$ is the Fourier transform of a triangular radial element centred on node $r_k$, projected with the geometry of the disk, and $N_e$ contains terms that are free in each epoch: $m=1$ at all radii, which absorbs errors of centring and pointing, and $m=2$--4 outside the radial range of the pattern. Both epochs were observed in Band~6, so that differences of optical depth or of emitting layer between bands do not enter, and a small height of the emitting dust above the midplane displaces the projected pattern equally in both epochs and does not affect its motion. The pattern has 286 coefficients, which for a given rotation enter linearly and are solved exactly. The $\chi^2$ of each epoch is normalized by its reduced $\chi^2$ (1.31 in 2017 and 1.30 in 2025). The result does not depend on these choices: with modes up to $m=8$ or $m=16$, radial nodes every 2.5 or 4~au, radial ranges of 28--70 or 32--62~au, or other priors of \texttt{frank} ($\alpha=1.3$, or $w_{\rm smooth}=10^{-3}$), the shear factor lies between $-0.05$ and $+0.15$, consistent with a rigid pattern, and Keplerian shear remains disfavoured, by $\Delta\chi^2=7$--23 depending on the information retained in the model.

\subsection*{Geometry of the disk}

The geometry was determined with a linear model in which rings ($m=0$, every 2~au to 140~au), the pattern and the nuisance terms are fitted together on a grid of inclination and position angle, with templates computed analytically from the Hankel transform of the radial elements. Fitted to each epoch separately, this model gives an inclination of $47.40\pm0.25^\circ$ and a position angle of $173.78\pm0.34^\circ$ in 2017, and an inclination of $47.90\pm0.17^\circ$ and a position angle of $172.62\pm0.34^\circ$ in 2025 (Extended Data Table~\ref{tab:ed_geom}). Allowing in addition a free scale factor of the $uv$ coordinates, which would absorb a difference of angular scale between the epochs such as one caused by an error in frequency, changes neither fit: the factor is $1.000\pm0.005$ in 2025, so the angular scale of the two epochs is the same. Restricting the visibilities of 2017 to the baselines of 2025 (49--2,816~k$\lambda$) moves its inclination by $+0.2^\circ$ towards that of 2025 ($47.60\pm0.29^\circ$) but leaves its position angle unchanged ($173.84\pm0.36^\circ$): the different coverage of the $uv$ plane accounts for part of the difference in inclination, but not for that in position angle. Running the full analysis with the 2017 data restricted in this way gives $f=0.20$ $[0.00, +0.45]$, within the statistical uncertainty of the adopted value, with Keplerian shear disfavoured by the same $\Delta\chi^2$ (15.0, against 14.2 with all baselines): the different coverage of the $uv$ plane does not change the result. Since a disk cannot change its orientation in eight years, we treat this difference as an effective geometry of each epoch, which may arise from the different coverage of the $uv$ plane in the two epochs or from the influence of the spiral on the fit, and the estimator profiles the shear factor over a grid of effective geometries: the inclination of 2017 (46.9--47.9$^\circ$) and the inclination (47.3--48.3$^\circ$) and position angle ($-1.6$ to $+0.5^\circ$ about the common value) of 2025, 180 combinations in all. The pattern templates were computed in two ways, by Fourier transform of the radial elements sampled on a grid of $0.01''$ and analytically; the two differ by 1--2 per cent in the visibilities. The geometry is thus determined to 0.2--$0.3^\circ$, and the separate-fit geometries of the two epochs differ by $0.5^\circ$ in inclination and $1.2^\circ$ in position angle, whereas a Keplerian pattern would be displaced by about $\pm6^\circ$ across the spiral relative to 40~au (Extended Data Fig.~\ref{fig:ed_shear}). The shear factor is nevertheless sensitive to the geometry at the level of about $0.5^\circ$, which is why the geometry of each epoch is fitted and why we test random errors of the geometry below. The residual images themselves depend little on the geometry: the spiral has the same shape for the adopted per-epoch geometry, for a common geometry, for the geometry of the gas and for a fit of the axisymmetric emission alone, and is only slightly weaker for the last (Extended Data Fig.~\ref{fig:ed_resgeo}).

\subsection*{Calibration of the estimator and tests}

To calibrate the estimator, the fitted pattern, computed with the analytic templates, was injected with $f=1$ or $f=0$ into the axisymmetric model of each epoch, with noise drawn from the weights scaled by the reduced $\chi^2$, a rotation common to both epochs within $\pm15^\circ$ and a rotation of each epoch with a dispersion of $3^\circ$, and analysed with the grid templates and the full profiling of the geometry, exactly as the data. Forty Keplerian simulations give $f=0.851\pm0.216$ (Shapiro--Wilk $p=0.51$) and forty rigid ones $-0.028\pm0.232$. A second set of 80 simulations, which adds to the 2025 epoch the difference of geometry measured in the data, between grid points, recovers $f=0.985\pm0.248$ and $0.085\pm0.261$, so this difference does not move a Keplerian pattern towards rigid rotation. Injections built with one form of the templates and analysed with the other recover the injected shear within 0.1.

On the data, the two forms of the templates applied to the adopted reduction, and the grid templates applied to the independent reduction with two amplitude self-calibrations, give $f=-0.02$, $-0.10$, $-0.10$ and $-0.15$. We adopt the mean of the first two, $-0.06$, and take the dispersion of the four, 0.055, as the systematic uncertainty, so that it includes the choices of calibration. The significance, $4.1\sigma$, is the distance to the mean of the Keplerian simulations in units of the statistical and systematic uncertainties added in quadrature, and is the same for both sets of simulations. A comparison of the two hypotheses that does not use the shear factor agrees: the $\chi^2$ of a Keplerian minus that of a rigid pattern, with the geometry of each epoch profiled in both, is $+14.2$ for the data, against $-24.6\pm12.1$ in Keplerian and $+22.1\pm14.3$ in rigid simulations, and no Keplerian simulation reaches the data.

The same estimator applied to the two long-baseline executions of 2017, each with the compact configuration and analysed as two epochs with the nominal dates, gives $f=-0.05$ $[-0.25, +0.20]$ and assigns the same effective geometry to both, as expected for observations of the same sky. Three of the four splits of the data into halves give $+0.20$, $-0.15$ and $+0.50$, within $1.5\sigma$ of the full data. The fourth, which uses the first long-baseline execution of 2017, gives $-0.64$; simulations of that split with its coverage and noise place it $2.6\sigma$ from a rigid pattern and $7.2\sigma$ from Keplerian shear. Finally, a pattern injected from 24 to 72~au and analysed from 30 to 66~au is recovered with $f=-0.01\pm0.14$ for a rigid pattern and $0.97\pm0.18$ for Keplerian shear, so the edges of the fitted range do not bias the result.

Finally, we tested the effect of errors in the geometry of each epoch with simulations in which the true inclination and position angle of 2017 and of 2025 differ at random from the common value, with a dispersion of $0.5^\circ$, larger than the uncertainties of the fit (Extended Data Table~\ref{tab:ed_geom}). They were analysed with the inclination and position angle of both epochs free within $\pm1^\circ$, in steps of $0.2^\circ$ in inclination. The 20 Keplerian simulations give $f=0.81\pm0.24$ and the 20 rigid ones $-0.07\pm0.31$: errors in the geometry neither create a rigid pattern nor hide Keplerian shear. The data analysed in the same way give $f=0.07$, with effective geometries of $47.36^\circ$ and $47.56^\circ$ and a common position angle, close to those of the adopted analysis; they remain consistent with a rigid pattern and lie $3.0\sigma$ from the Keplerian simulations, none of which reaches the data. With the geometry fitted to the data, as adopted, Keplerian shear is disfavoured at $4.1\sigma$; allowing in addition for random errors in the geometry larger than those of the fit, it is disfavoured at $3.0\sigma$.

We also applied the method of ref.~\cite{hiraide2026} for IM~Lup, in which the geometry of each epoch is fitted to the axisymmetric emission alone with \texttt{protomidpy}\cite{aizawa2024}. It gives inclinations and position angles of $46.49\pm0.05^\circ$ and $172.08\pm0.07^\circ$ in 2017 and $47.13\pm0.10^\circ$ and $172.71\pm0.13^\circ$ in 2025, slightly below the geometry fitted together with the spiral, as expected from the influence of the arms on a fit of the axisymmetric emission. With these geometries, the shear factor is $-0.33$ $[-0.65, +0.03]$ and $+0.05$ $[-0.24, +0.35]$ for the two forms of the templates, and Keplerian shear is disfavoured by $\Delta\chi^2=13.0$ and $9.5$: this method also gives a rigid pattern. If instead one of the \texttt{protomidpy} geometries is imposed on both epochs, the shear factor rises to 0.2--0.8. Simulations with the coverage, noise and fitted pattern of each epoch (ten per case) explain this. With a single true geometry, \texttt{protomidpy} recovers it without the pattern but is biased by about $-0.9^\circ$ in inclination and $-1.7^\circ$ in position angle with it, by amounts that change between the epochs as the spiral moves; imposing one \texttt{protomidpy} geometry on both epochs then leaves a rigid pattern rigid ($f\approx-0.1$). A rigid pattern with a real difference of geometry between the epochs ($+0.47^\circ$ in inclination, $+0.72^\circ$ in position angle) reproduces, partly by construction, the \texttt{protomidpy} geometries and all four shear factors of the data within $2\sigma$; a Keplerian one lies up to $3.3\sigma$ from them. The difference of position angle between the epochs is poorly determined ($+0.7^\circ$, $-1.2^\circ$ or none, depending on the fit), but all three cases give a rigid pattern (Extended Data Table~\ref{tab:ed_scen}).

To test whether fitting the geometry of each epoch could absorb a real shear, we analysed simulations of six scenarios, with a rigid or a Keplerian pattern and with no difference of geometry between the epochs, with the difference assigned to the data by the estimator, or with the larger difference measured by fitting each epoch separately, both with the geometry of each epoch profiled and with a single common geometry. Without a real difference, the estimator assigns no difference of geometry between the epochs ($+0.06\pm0.15^\circ$ in inclination and $-0.07\pm0.41^\circ$ in position angle for Keplerian shear) and recovers the same shear with either analysis ($0.80\pm0.19$ and $0.82\pm0.19$); with a real difference, it recovers that difference whether the pattern is rigid or Keplerian (Extended Data Table~\ref{tab:ed_scen}). The freedom of the geometry therefore does not absorb shear. The rigid pattern with the difference of geometry that the estimator assigns to the data ($+0.2^\circ$ in inclination, none in position angle) reproduces all the quantities measured in the data, the shear factor under both analyses, the assigned difference of geometry and, within $1.5\sigma$, $\Delta\chi^2$, whereas the Keplerian pattern without a difference reproduces the shear factor under neither analysis: the per-epoch geometry is justified by this comparison rather than assumed. The data give $f=-0.02$ with the geometry of each epoch profiled and $f=0.04$ with a common geometry, $4.1\sigma$ and $3.9\sigma$ from the corresponding Keplerian simulations, with the grid templates used in these simulations. With the analytic templates the data give $f=-0.10$ with the geometry of each epoch profiled but $f=0.50$ $[0.20, 0.80]$ with a common geometry, only $1.5\sigma$ from Keplerian simulations: the result therefore requires the geometry of each epoch to be fitted. The effective geometries also depend on the form of the templates (Extended Data Table~\ref{tab:ed_geom}).

This sensitivity arises at the shortest baselines. With the analytic templates and only projected baselines longer than 300~k$\lambda$ (the shortest cut at which the four geometries above agree, chosen after inspection of the data), the data give $f=-0.24$ to $+0.02$. In 20 rigid and 20 Keplerian simulations, with and without the difference of geometry above, this estimator is biased (medians of $-0.1$ to $-0.2$ for rigid and 0.6 to 0.8 for Keplerian patterns); corrected for the bias, the data give $f\approx0.1\pm0.3$. At every geometry the data lie among the rigid simulations and beyond all Keplerian ones, 2.1--$3.0\sigma$ from them: Keplerian shear is disfavoured at about $2.5\sigma$ independently of the geometry. This value is approximate, because the rigid simulations separate the hypotheses more strongly than the data do. With the grid templates the same cut gives $f=-0.5$ to $-0.9$.

\subsection*{Rotation of the pattern as a whole}

With $f=0$ and the effective geometry of each epoch profiled, the fit returns a rotation of the 2025 pattern relative to 2017 of $4.3^\circ$, with a dispersion of $0.3^\circ$ over the geometries weighted by their likelihood; simulations with a rigid pattern show that the recovered rotation is offset from the injected one by $-0.4\pm0.9^\circ$, which we correct. The images illustrate this rotation (Extended Data Fig.~\ref{fig:ed_rot}): the residual of 2017, rotated rigidly, agrees best with that of 2025 for a rotation of about $6^\circ$, within $1\sigma$ of the fit, but the correlation changes by less than 1 per cent between $2^\circ$ and $9.5^\circ$, and the Keplerian displacement lowers it only from 0.86 to 0.85; the comparison of images separates a rigid from a Keplerian displacement only weakly, because the displacements, about $0.03''$ at the radius of the spiral, are much smaller than the beam. The dominant uncertainty is the registration between the epochs. The null test gives $-1.2^\circ$, and null tests on a separate reduction of the same data gave $-1.9^\circ$ and $+3.0^\circ$; we adopt their root mean square, $2.5^\circ$, as a conservative registration error, for a total uncertainty of $2.7^\circ$. Drawing the rotation and the stellar mass from Gaussian distributions, $\Op=0.60\pm0.35\degyr$ corresponds to a corotation radius of about 70~au (53--126~au at $1\sigma$), larger than 46~au at 95 per cent confidence. The Keplerian angular speed is $0.53\degyr$ at the gap at 79~au and $0.22\degyr$ at 140~au, $0.2\sigma$ and $1.1\sigma$ from $\Op$; the present measurement does not distinguish between these locations of a possible driver. Fitting each arm separately, with the fitted pattern divided into the two halves in azimuth centred on its arms and each half rotated independently, gives rotations of $5.3^\circ$ and $4.2^\circ$ between the epochs, which agree within about $1^\circ$, much less than the Keplerian shear expected across the spiral: the two arms move together.

\subsection*{Gas rotation and Toomre parameter}

The $^{12}$CO $J=2$--1 cubes of 2017 and 2025 were imaged with a common round beam of $0.13''$ and channels of 0.35~km~s$^{-1}$, with a noise of 1.8 and 2.3~mJy~beam$^{-1}$ per channel. Emission from the Ophiuchus cloud contaminates velocities between 1.4 and 6.9~km~s$^{-1}$, around a systemic velocity of 4.2~km~s$^{-1}$, so the velocity of the peak of the line was fitted outside that band with a Keplerian model, with the inclination fixed to that of the continuum ($47.4^\circ$) and the systemic velocity, position angle, centre and height of the emitting surface free; the surface converges to $z/r=0.21\pm0.07$ in 2017 and 0.20 in 2025. The channels near the systemic velocity, which probe the minor axis of the disk where the kinematic signature of self-gravity reported in AB~Aur would appear\cite{speedie2024}, are dominated by emission and absorption from the Ophiuchus cloud (Extended Data Fig.~\ref{fig:ed_channels}), so that this signature cannot be tested with the present data. The position angle fitted to the CO, $175.7^\circ$ in 2017 and $172.0^\circ$ in 2025, brackets that of the continuum, $173.5^\circ$, and the geometry fitted to several CO lines by ref.~\cite{pezzotta2026}, $47.56^\circ$ and $174.80^\circ$, agrees with that of the continuum within $0.2^\circ$ in inclination and $1.3^\circ$ in position angle. The azimuthal velocity per ring, corrected for beam smearing, gives $1.07\pm0.05\,\Msun$ in 2017, $1.05\pm0.02\,\Msun$ in 2025 and $1.056\pm0.017\,\Msun$ jointly. With the emission surface of ref.~\cite{pezzotta2026} and \texttt{eddy}\cite{teague2019} the mass is higher by up to 3 per cent, which changes the difference of angular speed of the gas between 34 and 60~au, $1.07\degyr$, by less than 1.5 per cent. The templates of the shear analysis were computed with $1.031\,\Msun$, from an earlier fit of the CO with the inclination of a fit to the image of the continuum; with $1.056\,\Msun$ the Keplerian shear is 1.2 per cent larger, which would move a Keplerian pattern slightly further from the data, so the quoted significance is conservative. The angular speed scales as $M_\star^{1/2}$, so a 2.4 per cent change of mass changes the shear by 1.2 per cent. Keplerian fits to the rotation of the gas give $1.00$--$1.12\,\Msun$ (refs.~\cite{pezzotta2026,law2022}), which change the Keplerian shear by less than 3 per cent. Masses from pre-main-sequence tracks are lower, about $0.7\,\Msun$ (refs.~\cite{andrews2018,brownsevilla2021}), but the test compares the pattern with the rotation of the gas, which we measure directly; the dynamical mass is therefore the relevant one.

For the Toomre parameter we used $c_{\rm s}=(k_{\rm B}T/\mu m_{\rm H})^{1/2}$ with a mean molecular weight $\mu=2.37$ (ref.~\cite{kauffmann2008}) and the midplane temperature $T=35.2\,{\rm K}\,(r/100~{\rm au})^{-0.32}$ of ref.~\cite{pezzotta2026}, a surface density $\Sigma=M_{\rm d}(2\pi R_{\rm c}r)^{-1}\exp(-r/R_{\rm c})$ with $M_{\rm d}=0.210^{+0.045}_{-0.038}\,\Msun$ and $R_{\rm c}=647^{+193}_{-155}$~au from the same reference, and $\OK$ for $M_\star=1.056\pm0.017\,\Msun$. The uncertainties were propagated with 20,000 draws, treating the parameters as independent and the published intervals as split normal distributions. The values at the radii of the spiral are robust to the shape of the profile: for self-similar profiles $\Sigma\propto r^{-\gamma}\exp[-(r/R_{\rm c})^{2-\gamma}]$ with $\gamma=0.5$--1.5 and the same disk mass, $Q\geq8.6$ between 30 and 66~au, and $Q<1.5$ there would require a surface density 6 to 14 times higher.

\subsection*{Detection, compact sources and contrast of the spiral}

To test the detection, the pattern fitted to 2017 alone is used as a matched filter in 2021 and 2025: rotated by the fitted rigid rotation, its amplitude is fitted to the residual visibilities of each epoch, and its significance is calibrated by placing it at random azimuths; we quote the smaller of the formal and calibrated values. For Extended Data Fig.~\ref{fig:ed_signif}, each arm is isolated with an azimuthal window and divided into four radial bands, whose amplitudes are fitted together.

In the 2017 residual image at its native resolution, after removal of the smooth structure, the largest peak between 45 and 70~au is 3.3 times the local dispersion. Five times that dispersion, 116~$\mu$Jy, corresponds to less than 0.03 Earth masses of dust for optically thin emission at an assumed temperature of 30~K and a dust opacity of 2.3~cm$^2$~g$^{-1}$ at 1.3~mm (ref.~\cite{beckwith1990}, with $\beta=1$). At a common resolution of $0.14''$, the r.m.s. non-axisymmetric contrast between 30 and 66~au is 8.3 per cent in 2017 and 8.6 per cent in 2025, a ratio of $1.04\pm0.12$.

\backmatter



\bmhead{Acknowledgements}
This paper makes use of the following ALMA data: ADS/JAO.ALMA\#2016.1.00484.L, ADS/JAO.ALMA\#2019.1.01792.S and ADS/JAO.ALMA\#2024.1.00163.S. ALMA is a partnership of ESO (representing its member states), NSF (USA) and NINS (Japan), together with NRC (Canada), NSTC and ASIAA (Taiwan), and KASI (Republic of Korea), in cooperation with the Republic of Chile. The Joint ALMA Observatory is operated by ESO, AUI/NRAO and NAOJ. The work of N.V. is supported by the Millennium Institute for Subatomic Physics at the High Energy Frontier (SAPHIR), ANID Millennium Science Initiative Program ICN2019\_044. J.M. acknowledges support from ANID--Millennium Science Initiative Program NCN2024\_001. 

\bibliography{references}

\clearpage
\setcounter{figure}{0}\setcounter{table}{0}
\renewcommand{\figurename}{Extended Data Fig.}
\renewcommand{\tablename}{Extended Data Table}

\begin{figure}[p]
\centering
\includegraphics[width=\textwidth]{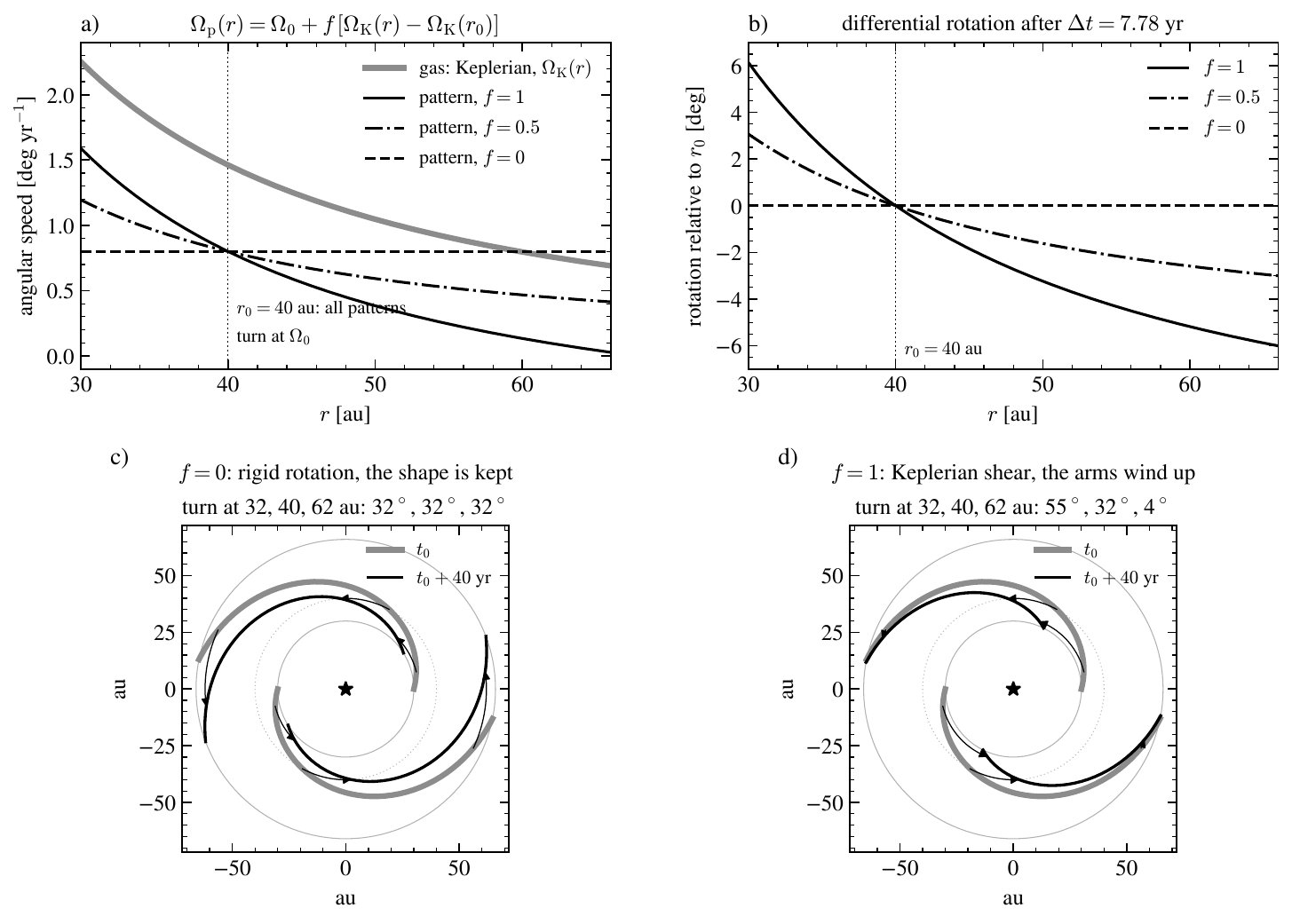}
\caption{Meaning of the shear factor. Analytic illustration, without data. a) Angular speed of the gas (grey) and of the pattern (black) for three values of $f$. Dotted line: reference radius $r_0=40$~au, where all patterns turn at the same speed $\Omega_0$, which is free in the fit and is set to $0.8\degyr$ for the drawing. b) Rotation at each radius after 7.78~yr, relative to $r_0$. c), d) A two-armed logarithmic spiral with a pitch angle of $15^\circ$ at a time $t_0$ and 40~yr later, for $f=0$ and $f=1$.}\label{fig:ed_shear}
\end{figure}

\begin{figure}[p]
\centering
\includegraphics[width=\textwidth]{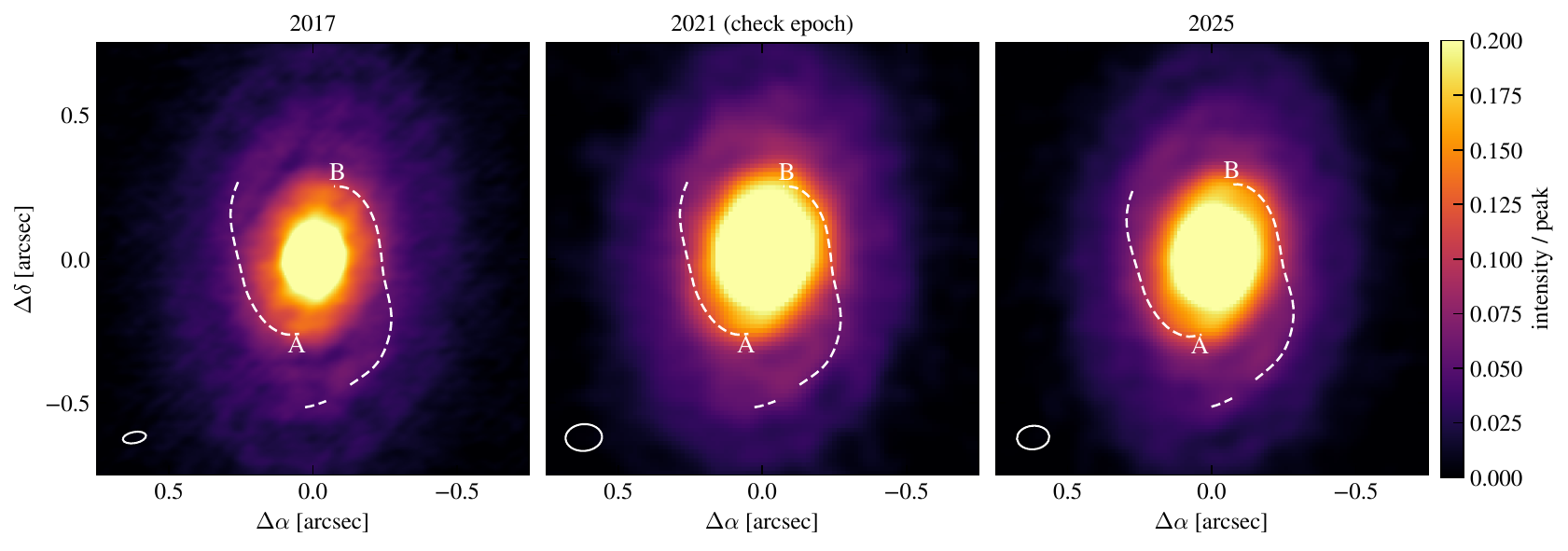}
\caption{Continuum images before subtraction of the axisymmetric model. Images of 2017, 2021 and 2025, each at its native resolution (CLEAN images made before the final amplitude self-calibration, shown for illustration) (beams of $0.08''\times0.04''$, $0.13''\times0.09''$ and $0.11''\times0.08''$, ellipses), in units of the peak intensity of each image and with a linear scale saturated at 0.2 of the peak to show the outer disk. Dashed lines: crests of the arms A and B of Fig.~\ref{fig:arms}, rotated by $4.3^\circ$ in 2025 and drawn without rotation in 2021.}\label{fig:ed_raw}
\end{figure}

\begin{figure}[p]
\centering
\includegraphics[width=\textwidth]{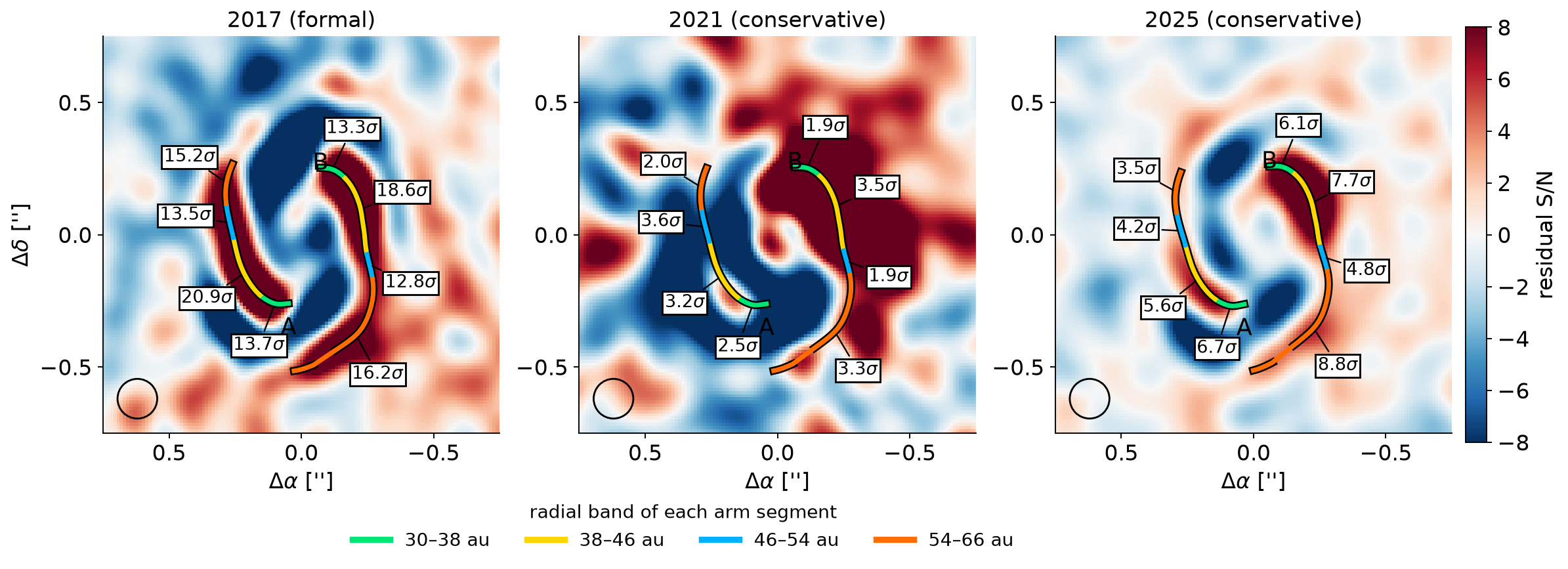}
\caption{Significance of the arm segments in each epoch. Each arm is divided into four radial bands. The amplitude of a template for each segment, made from the pattern fitted to 2017 alone and rotated by the rigid rotation of each epoch, is fitted to the residual visibilities of that epoch, and the label is the amplitude divided by its uncertainty: formal for 2017, whose data define the pattern, and for 2021 and 2025 the smaller of the formal value and that from the scatter of the same fit with the templates placed at 25 random azimuths. Background: the residual images of Fig.~\ref{fig:arms}; lines: the crests of Fig.~\ref{fig:arms}, rotated in the same way.}\label{fig:ed_signif}
\end{figure}

\begin{figure}[p]
\centering
\includegraphics[width=\textwidth]{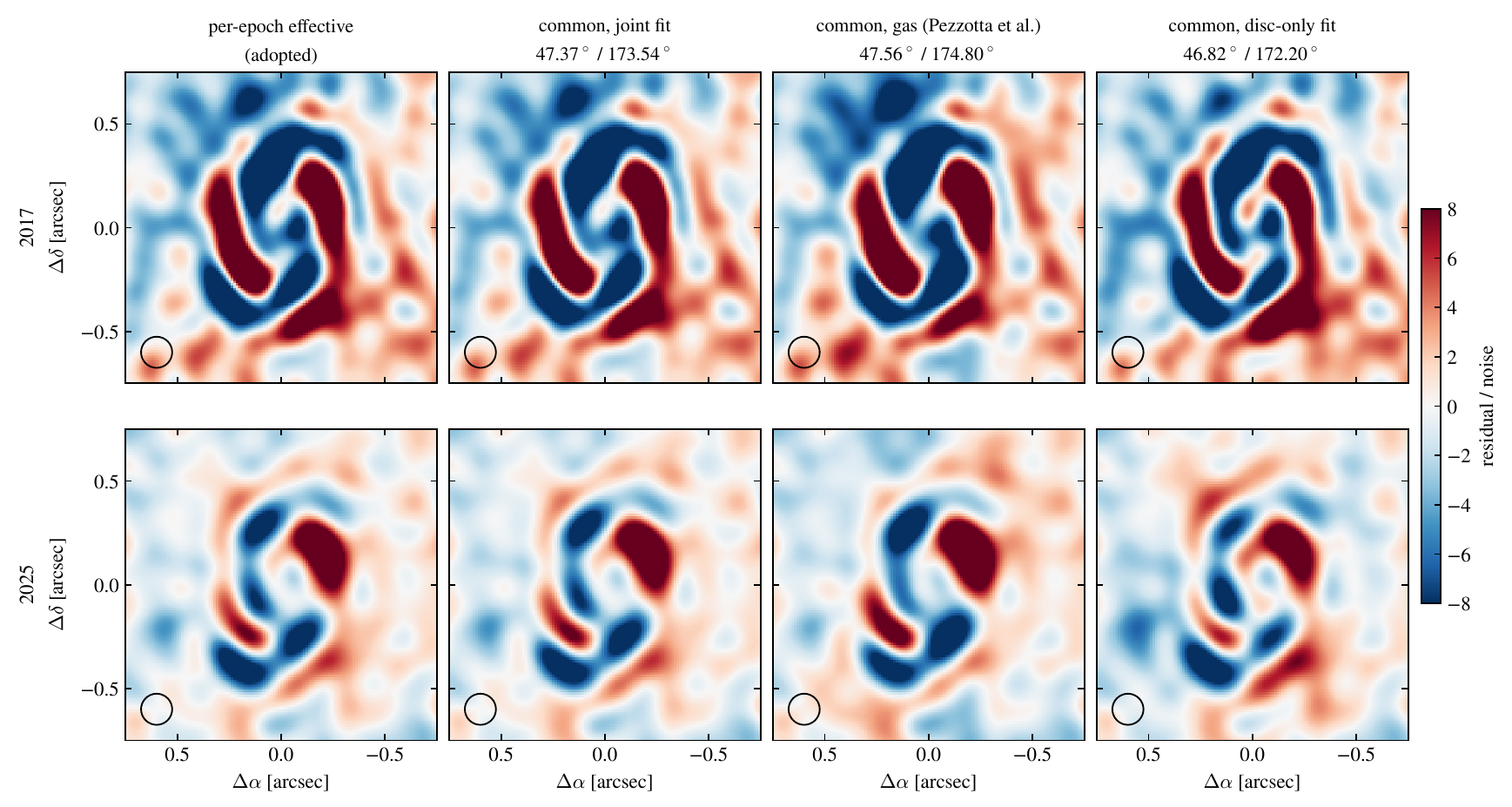}
\caption{Residual images for four geometries of the disk. Residuals of 2017 (top) and 2025 (bottom) after subtraction of the axisymmetric model fitted with each geometry: the per-epoch effective geometry adopted in this work, a common geometry from the joint fit of rings and pattern, the geometry of the gas\cite{pezzotta2026}, and a fit of the axisymmetric emission alone\cite{aizawa2026}. Dirty images by direct Fourier transform of the visibilities, with weights $w/(1+w/\tilde{w})$, where $\tilde{w}$ is the median weight, intermediate between natural and uniform weighting, and a Gaussian taper to a $0.15''$ beam (circle), in units of the noise in a corner of a $\pm1.2''$ field.}\label{fig:ed_resgeo}
\end{figure}

\begin{figure}[p]
\centering
\includegraphics[width=\textwidth]{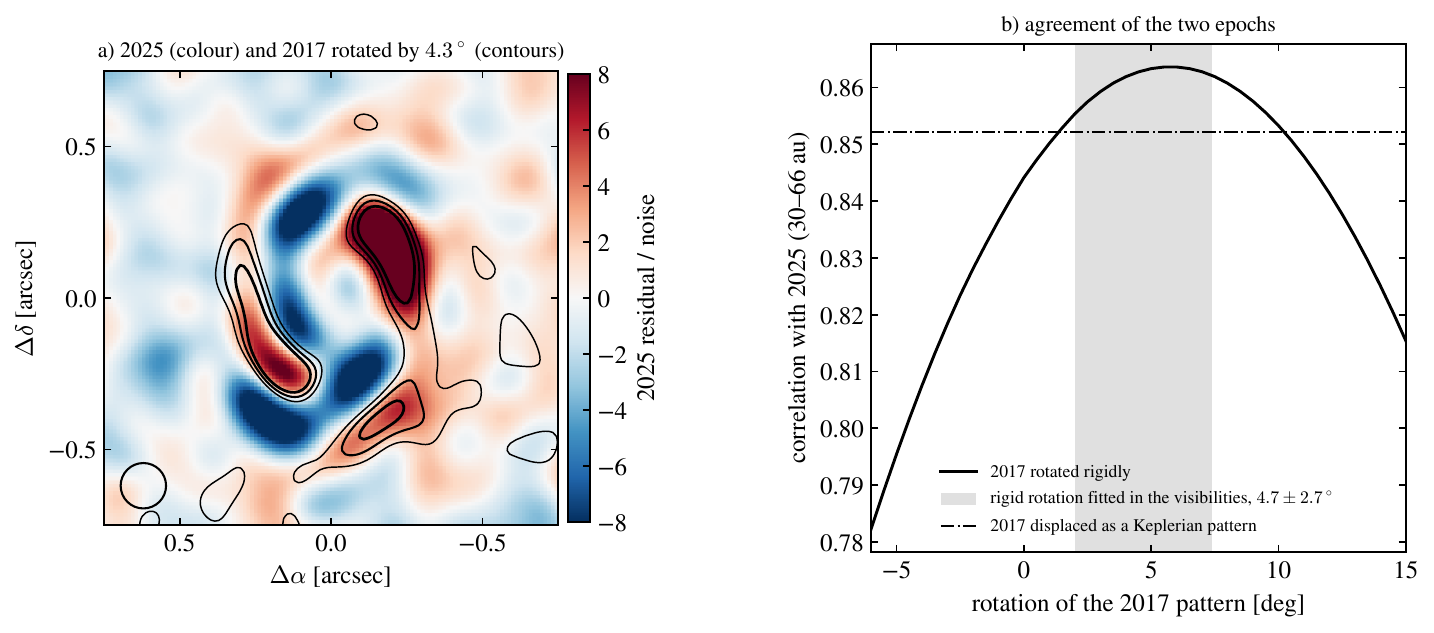}
\caption{Illustration of the rotation of the pattern between 2017 and 2025. a) Residual of 2025 (colour) with contours of the residual of 2017 rotated rigidly by $4.3^\circ$ (contours at 4, 8 and 12 times the noise), both at a resolution of $0.15''$ (the residual maps of Extended Data Fig.~\ref{fig:ed_resgeo} for the adopted geometry). The 2017 image is deprojected with the geometry of the joint fit ($47.4^\circ$, $173.5^\circ$), rotated in the plane of the disk and reprojected. b) Correlation between the two residuals, the Pearson coefficient between the pixels of the 2025 residual and of the rotated 2017 residual whose deprojected radius lies between 30 and 66~au, as a function of a rigid rotation of the 2017 pattern (solid line), compared with the rigid rotation fitted in the visibilities (grey band) and with the single value obtained with the 2017 pattern displaced as a Keplerian pattern ($4.3^\circ$ at 40~au plus the Keplerian shear over 7.78~yr; dash-dotted line). Pixels within a beam are correlated, so the curve has no formal uncertainty; the comparison of images is shown for illustration only; the measurement is made in the visibilities.}\label{fig:ed_rot}
\end{figure}

\begin{figure}[p]
\centering
\includegraphics[width=\textwidth]{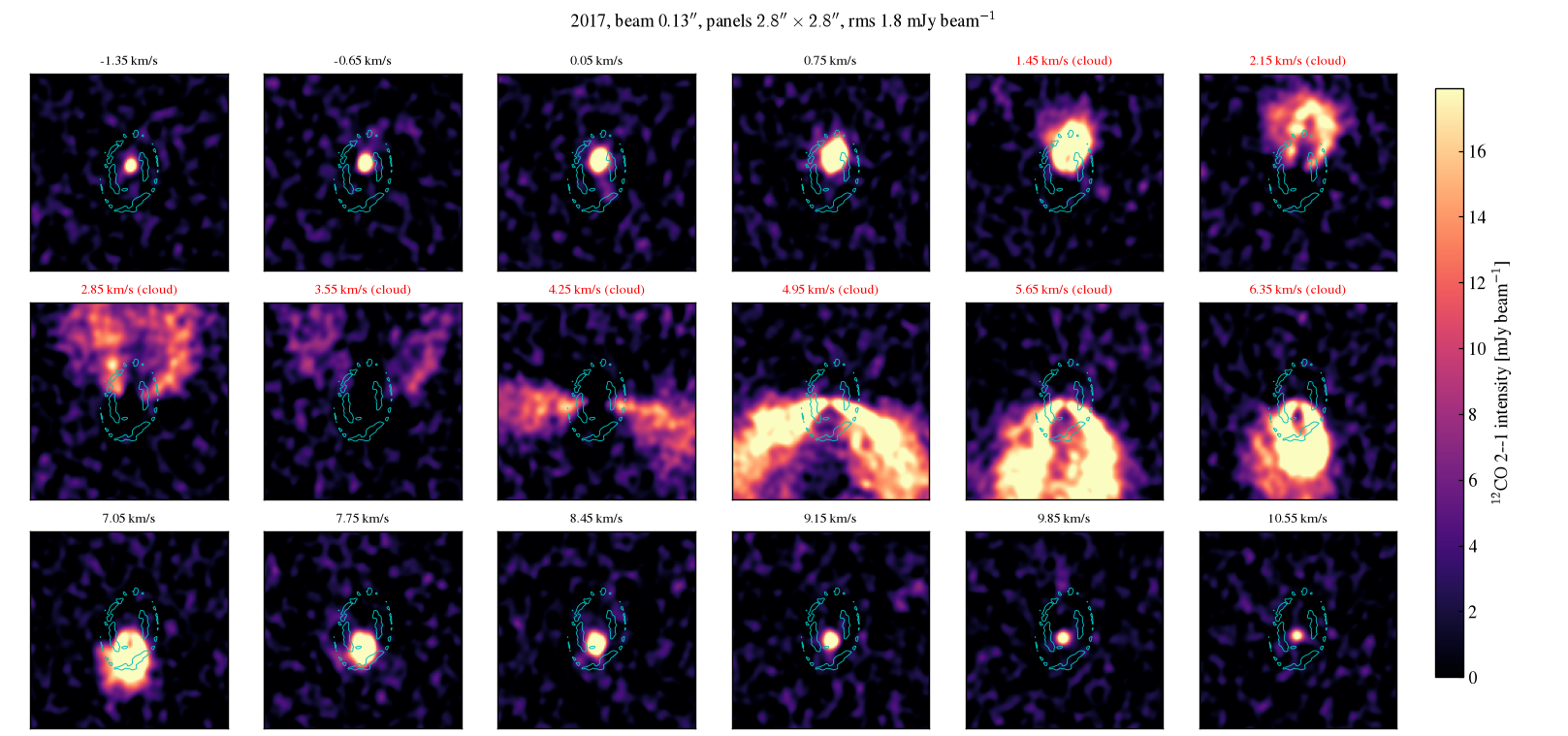}\\[0.5em]
\includegraphics[width=\textwidth]{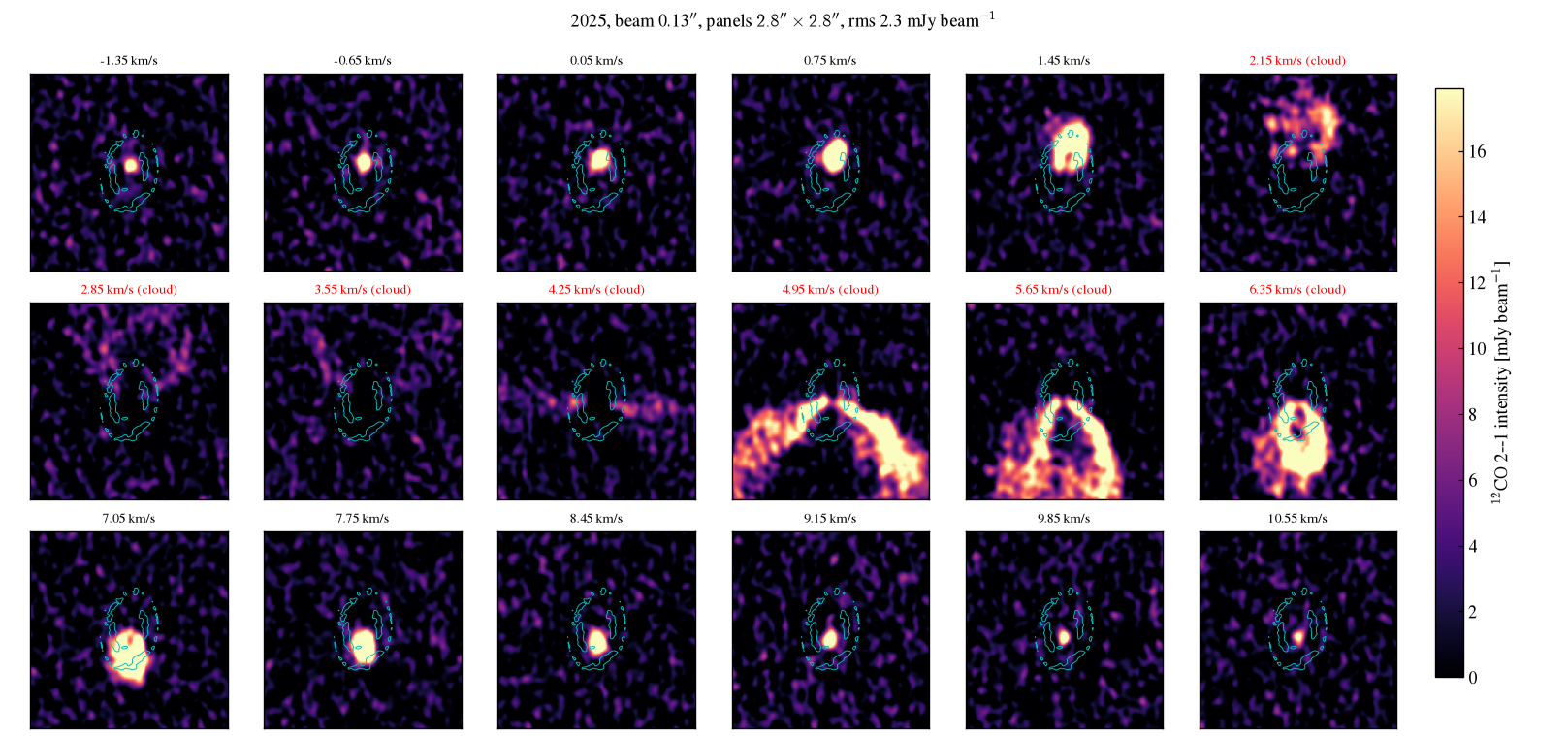}
\caption{Channel maps of $^{12}$CO $J=2$--1 in 2017 (top) and 2025 (bottom), with contours of the continuum residual. Channels marked in red are contaminated by emission and absorption from the Ophiuchus cloud; they include those near the systemic velocity of 4.2~km~s$^{-1}$, which probe the minor axis of the disk.}\label{fig:ed_channels}
\end{figure}

\begin{table}[p]
\caption{Geometry of the disk. Inclination and position angle from the fit of rings, pattern and nuisance terms to both epochs together and to each epoch separately, the separate-fit geometries and the difference between the epochs, the effective geometries of the estimator for the two forms of the templates, the geometries fitted to the axisymmetric emission alone with \texttt{protomidpy} in this work, and published values obtained from the axisymmetric continuum alone and from the gas.}\label{tab:ed_geom}
\footnotesize\setlength{\tabcolsep}{4pt}
\begin{tabular}{@{}lcc@{}}
\toprule
 & Inclination (deg) & Position angle (deg) \\
\midrule
Both epochs, rings and pattern & $47.37\pm0.21$ & $173.54\pm0.29$ \\
2017 separate fit, rings and pattern & $47.40\pm0.25$ & $173.78\pm0.34$ \\
2025 separate fit, rings and pattern & $47.90\pm0.17$ & $172.62\pm0.34$ \\
Difference 2025 $-$ 2017 & $+0.50\pm0.30$ & $-1.16\pm0.48$ \\
Effective geometry of the estimator, grid templates, 2017 / 2025 & 47.30 / 47.50 & 173.39 / 173.39 \\
Effective geometry of the estimator, analytic templates, 2017 / 2025 & 46.90 / 47.50 & 173.39 / 173.89 \\
\texttt{protomidpy}, 2017 / 2025 (this work) & 46.49 / 47.13 & 172.08 / 172.71 \\
Axisymmetric continuum alone\cite{aizawa2026} & 46.82 & 172.20 \\
Gas, several CO lines\cite{pezzotta2026} & 47.56 & 174.80 \\
\botrule
\end{tabular}
\end{table}

\begin{table}[p]
\caption{Test of the treatment of the geometry. Simulations of six scenarios (20 each), with a rigid ($f=0$) or a Keplerian ($f=1$) pattern and with no difference of geometry between the epochs, with the difference assigned to the data by the estimator ($+0.2^\circ$ in inclination, none in position angle) or with the difference measured by fitting each epoch separately ($+0.5^\circ$ and $-1.2^\circ$), from 2017 to 2025, analysed with the geometry of each epoch profiled and with a single common geometry. Columns: shear factor with each analysis; difference of inclination and of position angle (2025 $-$ 2017) assigned by the per-epoch analysis; improvement of $\chi^2$ of the per-epoch over the common-geometry fit. Mean and dispersion of the simulations. All analyses use the grid templates; with the analytic templates the data give $f=-0.10$ with the geometry of each epoch profiled but $f=0.50$ with a common geometry (Methods).}\label{tab:ed_scen}
\footnotesize\setlength{\tabcolsep}{3pt}
\begin{tabular}{@{}lccccc@{}}
\toprule
Scenario & $f$ (per epoch) & $f$ (common) & $\Delta i$ (deg) & $\Delta$PA (deg) & $\Delta\chi^2$ \\
\midrule
Rigid, difference $+0.2^\circ$, $0^\circ$ & $0.05\pm0.28$ & $0.09\pm0.25$ & $+0.11\pm0.19$ & $-0.12\pm0.43$ & $2.5\pm2.6$ \\
Keplerian, difference $+0.2^\circ$, $0^\circ$ & $0.87\pm0.20$ & $0.90\pm0.20$ & $+0.08\pm0.18$ & $-0.07\pm0.41$ & $2.1\pm4.2$ \\
Rigid, difference $+0.5^\circ$, $-1.2^\circ$ & $0.11\pm0.28$ & $0.17\pm0.28$ & $+0.29\pm0.19$ & $-1.30\pm0.35$ & $19.5\pm9.9$ \\
Keplerian, difference $+0.5^\circ$, $-1.2^\circ$ & $0.95\pm0.23$ & $1.00\pm0.25$ & $+0.19\pm0.19$ & $-1.19\pm0.37$ & $17.6\pm10.1$ \\
Rigid, no difference & $0.00\pm0.26$ & $0.01\pm0.25$ & $+0.04\pm0.12$ & $-0.12\pm0.36$ & $2.0\pm2.2$ \\
Keplerian, no difference & $0.80\pm0.19$ & $0.82\pm0.19$ & $+0.06\pm0.15$ & $-0.07\pm0.41$ & $1.6\pm3.0$ \\
\midrule
Data & $-0.02$ & $0.04$ & $+0.20$ & $0.00$ & $6.3$ \\
\botrule
\end{tabular}
\end{table}

\end{document}